\documentclass[aps,prl,reprint,10pt,raggedbottom,superscriptaddress,nofootinbib]{revtex4-2}
\usepackage{amsmath,amssymb,amsthm,microtype}
\usepackage[colorlinks=true,linkcolor=blue,citecolor=blue,urlcolor=blue]{hyperref}
\hypersetup{pdftitle={Distillability Implies Many-Copy Bell Nonlocality},pdfauthor={Yu-Xuan Zhang and Jing-Ling Chen}}
\makeatletter
\let\auto@bib@innerbib\@empty
\makeatother
\newtheorem{theorem}{Theorem}
\DeclareMathOperator{\Tr}{Tr}
\newcommand{\id}{\mathbb I}

\begin{document}
\title{Distillability Implies Many-Copy Bell Nonlocality}
\author{Yu-Xuan Zhang}
\affiliation{Theoretical Physics Division, Chern Institute of Mathematics, Nankai University, Tianjin 300071, People's Republic of China}
\author{Peng Wang}
\affiliation{School of Computer and Artificial Intelligence, Southwest Minzu University, Chengdu 610225, China}
\author{Jing-Ling Chen}
\email{chenjl@nankai.edu.cn}
\affiliation{Theoretical Physics Division, Chern Institute of Mathematics, Nankai University, Tianjin 300071, People's Republic of China}
\date{December 16, 2026}
\begin{abstract}
We prove that every finite-dimensional bipartite state distillable by local operations and two-way classical communication violates a Bell inequality on finitely many copies. Each observer performs one joint projective measurement on the particles received from the source. The observers act independently, and every trial enters the Bell test. It follows that entanglement and many-copy Bell nonlocality are equivalent in dimensions $2\times2$ and $2\times3$. For a qubit and a qutrit, the number of copies needed to reveal Bell nonlocality can be arbitrarily large. For a two-qubit isotropic state of visibility $1/2$ subject to one-sided erasure, we show that the minimum number of copies grows as $\Theta(\log\log(1/\eta))$ as the survival probability $\eta$ tends to zero.
\end{abstract}
\maketitle
\raggedbottom

\emph{Introduction.---}
In 1964, Bell showed that the spin correlations of two particles in a singlet state are incompatible with a local hidden-variable (LHV) model~\cite{Bell}. In such a model, Alice and Bob share a random variable and each obtains an outcome determined by this variable and the local measurement setting. For every entangled pure state of two particles, Alice and Bob can choose measurements that violate the Clauser--Horne--Shimony--Holt (CHSH) inequality~\cite{CHSH,Gisin,GisinPeres}. For a mixed state, all measurements on a single pair may admit a local description even when the pair is entangled~\cite{Review,QuantumReview}.

In 1989, Werner constructed an LHV model for all projective measurements (PVMs) on certain entangled states~\cite{Werner}. Barrett later gave a model for arbitrary positive operator-valued measurements (POVMs) on sufficiently noisy Werner states~\cite{Barrett}. Subsequent work studied how much noise is needed for a local model~\cite{Augusiak} and how to construct such models numerically~\cite{Hirsch,CavalcantiAlgo,HirschWerner}. If a source emits independent pairs in one of these states, Alice and Bob can use a fresh hidden variable for each pair. In this way the model accounts for all their observations as long as they measure the pairs one at a time.

Suppose now that Alice stores her particles and measures them jointly, and Bob does the same. Each observer can then measure in a basis whose vectors are entangled across the local particles~\cite{Liang}. Whether the model for the individual pairs extends to these new settings is a separate question. In 2012, Palazuelos showed that some states admitting an LHV model for all POVMs on one copy violate a Bell inequality on several copies~\cite{Palazuelos}. This phenomenon is called superactivation of Bell nonlocality. It raises the question of whether every entangled state violates a Bell inequality on some finite number of copies.

Cavalcanti \emph{et al.} answered this question for states useful for standard teleportation~\cite{Tele}. In local dimension $d$, an overlap greater than $1/d$ with a maximally entangled state suffices to surpass the classical teleportation fidelity~\cite{Singlet}. They showed that the same condition suffices for a Bell violation on finitely many copies. Entanglement distillation gives Alice and Bob a way to obtain a pair with an overlap arbitrarily close to one~\cite{BBPSSW,BDSW}. In particular, every entangled two-qubit state can be distilled~\cite{HHH97}.

Why does distillation leave the question open even for two qubits? Alice and Bob exchange classical messages during distillation. They use the messages to decide which pairs to keep and which operations to perform on them. The subsequent Bell test probes the pairs selected by this procedure. To demonstrate Bell nonlocality of the original copies, Alice and Bob must obtain the violation by choosing their measurements locally and including all the outcomes.

The role of selection is particularly clear in hidden nonlocality~\cite{Popescu,GisinFilter}. An entangled state can admit an LHV model for every POVM, yet violate a Bell inequality when Alice and Bob first apply local filters and keep the pairs for which both filters succeed~\cite{HirschHidden}. Peres studied how joint filtering on several copies can reveal a violation~\cite{PeresCollect}. Masanes proved that a state is distillable if and only if a finite number of copies can violate the CHSH inequality after local filtering~\cite{Masanes}. This leaves open whether the copies themselves violate a Bell inequality when the failures are included.

In this work, we prove that distillability implies Bell nonlocality on finitely many copies. Alice and Bob each perform one joint PVM on their share of the original copies. The key observation is that the frequency with which both filters succeed limits how strongly a local model can correlate the answers it gives on those trials. Incorporating this frequency into the Bell inequality allows us to use even a very rare outcome of distillation.

For two qubits and for a qubit and a qutrit, this result gives a complete answer. Every entangled state in these dimensions violates a Bell inequality on sufficiently many copies. Can the local dimensions alone tell us how many copies suffice? We show that already for a qubit and a qutrit the number can be arbitrarily large. We keep the state of each surviving pair fixed and vary the probability $\eta$ that Bob receives his particle. The minimum number of copies grows doubly logarithmically in $1/\eta$.

We first relate distillation to the measurements available in a Bell experiment. We then derive the Bell inequality and prove the result for distillable states. Finally, we obtain bounds on the number of copies under one-sided erasure and discuss their implications.

\emph{Distillation and local filtering.---}
Let Alice and Bob share $N$ copies of a bipartite state $\rho$. For settings $x$ and $y$, they measure their respective particles with POVMs $\{A_{a|x}\}$ and $\{B_{b|y}\}$. Their measurements give the probabilities
\begin{equation}
 P(a,b|x,y)=\Tr[(A_{a|x}\otimes B_{b|y})\rho^{\otimes N}].
 \label{eq:experiment}
\end{equation}
In an LHV model each value of the shared variable specifies outcomes for all the local settings. A Bell inequality bounds a linear combination of the probabilities for all such assignments and their mixtures.

Write $\Phi_d$ for the projector onto $|\Phi_d\rangle=d^{-1/2}\sum_{i=1}^d|ii\rangle$. Suppose $\rho$ is distillable. Choose a protocol on $k$ copies whose two-qubit output has overlap greater than $1/2$ with $\Phi_2$~\cite{HHH98}. The output is an average over the possible sequences of local outcomes and classical messages. Since the overlap is linear in the state, at least one sequence of positive probability gives a pair with the required overlap.

Fix this sequence in advance. At every stage Alice knows which operation she would perform upon receiving the prescribed message from Bob. The same holds for Bob. Each can therefore carry out the local operations for this sequence independently and report success if the local outcomes agree with it. The two operations are local filters. When both succeed, with probability $p$, the normalized state $\omega$ of the pair satisfies
\begin{equation}
 f=\Tr(\Phi_2\omega)>\frac12 .
 \label{eq:branch}
\end{equation}
Alice knows whether her filter succeeded and Bob knows whether his succeeded. Either may report success when the other reports failure.

Consider $n$ blocks of $k$ copies each. When the filters succeed on every block, Alice and Bob share $\omega^{\otimes n}$ in local dimension $D=2^n$. Since $\Phi_D=\Phi_2^{\otimes n}$, the overlap of these pairs with $\Phi_D$ exceeds the teleportation threshold $1/D$ by a factor
\begin{equation}
 D\Tr(\Phi_D\omega^{\otimes n})=(2f)^n.
 \label{eq:gain}
\end{equation}
It is this growing factor that gives a Bell violation on the selected pairs for large $n$~\cite{Tele}. At the same time the probability of obtaining all $n$ pairs is $p^n$. For $p<1$ the fraction of trials contributing to this violation therefore decreases exponentially as well.

In Eq.~\eqref{eq:experiment} a failure of either filter is a possible measurement outcome. An LHV model can let the setting influence whether a filter reports success~\cite{Pearle}. The distribution of hidden variables among the joint successes may then vary from one pair of settings to another~\cite{Clauser,Eberhard,Massar}. To use Eq.~\eqref{eq:gain} on the original copies, we need to know how strongly a local model can correlate its answers when it can also choose which settings to answer.

\emph{A Bell inequality with a failure outcome.---}
To use the overlap in Eq.~\eqref{eq:gain}, we turn to the Khot--Vishnoi game~\cite{Khot,KV}. In this game a referee gives Alice an orthonormal basis of $D$ real vectors with entries $\pm1/\sqrt D$. To obtain Bob's basis the referee reverses the signs of a random set of coordinates in every vector of Alice's basis. Alice and Bob each report a vector from the basis received. They win if the same sign changes take Alice's vector to Bob's. For any choice of Alice's answer, just one of Bob's $D$ answers wins.

Alice and Bob play by measuring in the given bases. On $\Phi_D$, two measurements in the same real basis always give identical outcomes. When the bases differ by sign changes, the probability of winning is the squared inner product of corresponding vectors. We choose the probability of a sign change so that this inner product has mean $1/n$. The winning probability on $\Phi_D$ is then at least $1/n^2$. Averaging over the random bases preserves the contribution of the maximally entangled component of any state $\sigma$. More precisely, the winning probability $w(\sigma)$ satisfies
\begin{equation}
 w(\sigma)\geq\frac{1}{n^2}\Tr(\Phi_D\sigma).
 \label{eq:quantum}
\end{equation}

To play on the original copies, Alice combines her filters and the basis measurement into a single POVM. She reports a basis vector if her filters all succeed and $\varnothing$ otherwise. Bob does the same on his side. A basis vector is a valid answer, and a failure on either side counts as a loss.

We use two probabilities from this experiment. The first is the winning probability $W$, averaged over the pairs of bases in the game. The second is the probability $Q$ of two valid answers, averaged over independent uniform choices of the two bases. Both are linear combinations of the same data in Eq.~\eqref{eq:experiment}. For the quantum measurements the filters are fixed independently of the bases. Thus
\begin{equation}
 W=p^n w(\omega^{\otimes n}),\qquad Q=p^n .
 \label{eq:rates}
\end{equation}

Why use independent settings for $Q$? For a fixed hidden variable $\lambda$, Alice can choose which of her bases to answer and Bob can choose which of his to answer. If they answer on fractions $r_A$ and $r_B$ of their respective bases, independent choices give $Q_\lambda=r_A r_B$. In the game, however, the bases are correlated. Alice and Bob can try to select sets of bases for which their answers are especially likely to match. The Bonami--Beckner inequality bounds how often a random change of signs can take an answer in one set to its partner in the other~\cite{Bonami,Beckner}. It gives
\[
 W_\lambda\leq\frac4D(r_A r_B)^{n/(n+1)} .
\]
By concavity, averaging over the hidden variable gives for every LHV model
\begin{equation}
 W\leq\frac{4}{D}Q^{n/(n+1)} .
 \label{eq:local}
\end{equation}

For any fixed $q>0$, the tangent to the right-hand side at $Q=q$ gives the linear Bell inequality
\begin{equation}
 W\leq\frac{4}{Dq^{1/(n+1)}}\frac{q+nQ}{n+1}.
 \label{eq:linear}
\end{equation}
Here $q$ is chosen before the experiment, while $Q$ is measured. The two bounds agree at $Q=q$.

\emph{Bell nonlocality of distillable states.---}
We take $q=p^n$ in Eq.~\eqref{eq:linear}. To see how the probability of success enters the Bell test, suppose Alice and Bob each report a uniformly random vector whenever their own filters succeed. They win with probability $p^n/D$. For the same frequency of joint successes, Eq.~\eqref{eq:local} allows a local model to improve on random answers by a factor of at most $4p^{-n/(n+1)}\leq4/p$. For the basis measurements, Eqs.~\eqref{eq:quantum} and \eqref{eq:rates} give
\begin{equation}
 \frac{W}{p^n/D}\geq\frac{(2f)^n}{n^2}.
 \label{eq:advantage}
\end{equation}
Thus the advantage of a local model stays bounded as the number of blocks increases. The quantum advantage grows exponentially since $f>1/2$. However rarely the chosen branch of distillation occurs, some finite $n$ gives a Bell violation.

The filters and the final basis measurement together give a POVM. To realize the violation with PVMs, we use the fact that local projections on finitely many copies of a distillable state can give an entangled two-qubit state~\cite{HHH98}. If both reduced states are maximally mixed, the projected state is Bell diagonal in suitable local bases. Its largest Bell weight exceeds $1/2$~\cite{Peres,HHH}. The observers can then measure directly in the game bases on the projected subspaces and assign their orthogonal complements to failure.

Otherwise one observer, say Bob, has a reduced state with unequal eigenvalues. A filter on Bob's side alone can bring the overlap above $1/2$~\cite{Reduction,Verstraete}. The unequal eigenvalues also allow him to implement this filter projectively. With a qubit initially in a pure state, Bob can record the success or failure of all his filters in two orthogonal states of that qubit. He can obtain a nearly pure qubit from the original copies by concentrating the bias of several additional projected qubits into one. The error decreases exponentially with their number~\cite{Hoeffding}.

Using a number of extra blocks proportional to $n$ keeps the error smaller than the probability that all of Bob's filters succeed. The local advantage then remains bounded, while the quantum advantage still grows exponentially. The resulting measurements are PVMs on the original particles. We give the explicit measurements and the full derivation of the Bell bounds in the Supplemental Material. We have proved the following result.
\begin{theorem}\label{thm:main}
For every finite-dimensional bipartite state $\rho$ distillable by local operations and two-way classical communication, some finite tensor power $\rho^{\otimes N}$ violates a Bell inequality under local projective measurements.
\end{theorem}

\emph{The number of copies under one-sided erasure.---}
How does the number of copies depend on the probability of obtaining an entangled pair? We can vary this probability independently of the state of the pair by introducing loss on Bob's side~\cite{Cabello,Brunner}. Let a source emit pairs in the two-qubit isotropic state $\tau=\Phi_2/2+\id_4/8$. It has overlap $5/8$ with $\Phi_2$ and admits an LHV model for all POVMs on one copy~\cite{Zhang,Renner}. Bob receives his particle with probability $\eta$. An orthogonal flag $|e\rangle$ records an erasure. The resulting state of a qubit and a qutrit is
\begin{equation}
 \rho_\eta=\eta\tau+(1-\eta)\frac{\id_2}{2}\otimes|e\rangle\langle e|.
 \label{eq:erasure}
\end{equation}
A projection onto Bob's qubit subspace recovers $\tau$ with probability $\eta$. Thus $\rho_\eta$ is distillable for every $\eta>0$. Let $N(\eta)$ denote the least number of copies giving a Bell violation under arbitrary local POVMs.

On $n$ copies Alice always measures in her game basis. Bob measures in his basis when all $n$ particles arrive and reports failure otherwise. With $p=\eta$, Eq.~\eqref{eq:linear} bounds the advantage of a local model over random answers by $4/\eta$. This bound treats the two observers symmetrically, although only Bob's particles can be lost.

Since Alice always answers, we can use Bob's probability of answering, $\eta^n$, in the Bell inequality. To limit the advantage Bob can gain by choosing which questions to answer, we make his basis less correlated with Alice's by increasing the probability of a sign change. This also reduces the quantum winning probability. We balance these two effects so that the ratio $R_n$ of the quantum winning probability to the local bound satisfies
\begin{equation}
 R_n\geq c\,\frac{(5/4)^n}{n^2\log(2/\eta)}
 \label{eq:asymmetric}
\end{equation}
for a constant $c>0$ independent of $n\geq2$ and $\eta$. Here $5/4$ is twice the overlap of the surviving pair. The exponential growth in Eq.~\eqref{eq:asymmetric} compensates for the logarithmic dependence on loss once $n$ is of order $\log\log(1/\eta)$.

For the converse, consider each possible set of positions at which Bob receives a particle. Mixing the state for that set with a sufficient fraction of the completely erased state makes Bob's effective measurements jointly measurable~\cite{Sekatski,Critical}. One measurement then supplies the hidden variable for Bob's responses and a conditional state for Alice, giving a local model for all POVMs~\cite{Wiseman,UolaJoint}. To obtain a model for $\rho_\eta^{\otimes n}$, the probability of complete erasure must suffice for all these mixtures together. Summing the required weights in the construction of Ref.~\cite{Critical} shows that this holds whenever
\begin{equation}
 \log(1/\eta)\geq C\,2^n
 \label{eq:localerasure}
\end{equation}
for a constant $C>0$. Thus all measurements on up to $\log_2[\log(1/\eta)/C]$ copies admit a local model. Together with Eq.~\eqref{eq:asymmetric} this gives our second result.
\begin{theorem}\label{thm:erasure}
For the $2\times3$ state $\rho_\eta$ in Eq.~\eqref{eq:erasure}, the minimum number of copies needed to violate a Bell inequality satisfies
\begin{equation}
 N(\eta)=\Theta\bigl(\log\log(1/\eta)\bigr),\qquad \eta\downarrow0 .
 \label{eq:order}
\end{equation}
Projective measurements suffice to attain this order.
\end{theorem}

\emph{Discussion and outlook.---}
For two qubits, every entangled state is distillable~\cite{HHH97}. The same holds for a qubit and a qutrit. Indeed, the partial transpose on the qubit of an entangled qubit--qutrit state has a negative eigenvalue~\cite{Peres,HHH}. The corresponding eigenvector has Schmidt rank two. Projecting the qutrit onto the span of its two Schmidt vectors preserves the negative expectation value and gives an entangled two-qubit state~\cite{HHH98}. Since tensor powers of a separable state remain separable, Theorem~\ref{thm:main} gives the following characterization in both dimensions,
\begin{equation}
 \rho\ \text{is separable}\quad\Longleftrightarrow\quad
 \rho^{\otimes N}\ \text{is Bell local for all }N.
 \label{eq:equivalence}
\end{equation}

For a source emitting entangled qubit pairs, a local model may explain all the data obtained by measuring the particles as they arrive. Equation~\eqref{eq:equivalence} shows that a change in how Alice and Bob collect the data can reveal the entanglement of this same source. They store several pairs, choose one setting each and record one outcome each. The choice of which pairs enter the test is fixed before the source emits the first pair. This is important because in a test on filtered pairs the two observers would decide which pairs to keep by comparing their outcomes.

The number of pairs needed for such a test depends on the state. For any prescribed number of copies, Eq.~\eqref{eq:localerasure} gives entangled states of a qubit and a qutrit for which every experiment on those copies has a local explanation. At every fixed nonzero transmission probability, increasing the number of copies eventually gives a violation. In this family the state of the surviving pairs, and hence their entanglement, is the same throughout.

One might expect that Alice and Bob must at least collect enough pairs for Bob to be likely to receive one particle. In fact, at the minimum number of copies the probability of receiving even one satisfies
\begin{equation}
 1-(1-\eta)^{N(\eta)}\leq\eta N(\eta)\longrightarrow0.
 \label{eq:arrival}
\end{equation}
Thus a Bell violation is possible even when almost every run leaves Bob with erasure flags alone. Theorem~\ref{thm:erasure} concerns the number of pairs measured together in a single run. Estimating the Bell probabilities can take many repetitions, since in our construction the two observers give valid answers together only when all the particles reach Bob.

When only some particles arrive, Bob knows their positions. Alice's reduced state is the same for every set of surviving positions. To use these partial arrivals, one would have to find measurements for Alice that give useful correlations with several different subsets of Bob's particles. This may help determine the leading coefficient in Eq.~\eqref{eq:order}.

For general bipartite states the remaining question concerns bound entanglement. Every two-qubit pair obtained from finitely many copies of a bound entangled state by local filtering is separable~\cite{HHH98}. Yet some bound entangled states violate a Bell inequality already on one copy~\cite{Vertesi,Pal}. It remains to determine whether any bound entangled state admits a local model for all joint measurements on every finite tensor power.

\emph{Note added.---}
The research notes posted on Zenodo on December~9,~2026~\cite{Zenodo} contain an earlier version of our proof that distillability implies many-copy Bell nonlocality. Barizien \emph{et al.} independently established the same result in their preprint~\cite{Barizien}, submitted to arXiv on December~15,~2026. Following correspondence between our group and Brunner \emph{et al.}, both groups agreed to acknowledge the two works as independent.

\emph{Use of AI.---}
GPT-6 Astra Pro (OpenAI) was used to help develop a structured proof from the first author's original research materials. GPT-6.3 Astra (OpenAI) was used to assist with the wording of the final manuscript. The authors verified the proof, reviewed and edited the manuscript, and take full responsibility for its content.

\begin{acknowledgments}
This work is supported by the Quantum Science and Technology--National Science and Technology Major Project (Grant No. 2024ZD0301000).
\end{acknowledgments}

\end{document}


\title{Supplemental Material for ``Distillability Implies Many-Copy Bell Nonlocality''}
\author{Yu-Xuan Zhang}
\affiliation{Theoretical Physics Division, Chern Institute of Mathematics, Nankai University, Tianjin 300071, People's Republic of China}
\author{Peng Wang}
\affiliation{School of Computer and Artificial Intelligence, Southwest Minzu University, Chengdu 610225, China}
\author{Jing-Ling Chen}
\email{chenjl@nankai.edu.cn}
\affiliation{Theoretical Physics Division, Chern Institute of Mathematics, Nankai University, Tianjin 300071, People's Republic of China}
\date{December 16, 2026}

\maketitle

\section{Local filtering and Bell inequalities}

Consider a bipartite state $\rho$ on a finite-dimensional space $\mathcal H_A\otimes\mathcal H_B$. Write
\begin{eqnarray}
 \ket{\Phi_d}=\frac{1}{\sqrt d}\sum_{i=1}^d\ket{ii},\qquad
 \Phi_d=\ket{\Phi_d}\bra{\Phi_d}.
 \label{eq:sm-phi}
\end{eqnarray}
If $\rho$ is distillable by local operations and two-way classical communication, Alice and Bob can obtain a pair of qubits with overlap greater than $1/2$ with $\Phi_2$ from some finite number $k$ of copies~\cite{HHH97,HHH98}. Include the local corrections in the protocol and retain one output pair.

Let $r$ specify all the local outcomes and classical messages of a branch of the protocol. We refine each local outcome by specifying a Kraus operator, including the Kraus indices for systems that are discarded. The ordered products of these operators on the two sides give contractions $K_{A,r}:\mathcal H_A^{\otimes k}\to\mathbb C^2$ and $K_{B,r}:\mathcal H_B^{\otimes k}\to\mathbb C^2$. Write $K_r=K_{A,r}\otimes K_{B,r}$. If $\mathcal R$ is the set of branches on which the protocol returns a pair, their probabilities $p_r$ and normalized output states $\omega_r$ satisfy
\begin{eqnarray}
 p_r\omega_r=K_r\rho^{\otimes k}K_r^\dagger,\qquad
 \frac{\sum_{r\in\mathcal R}p_r\Tr(\Phi_2\omega_r)}
 {\sum_{r\in\mathcal R}p_r}>\frac12 .
 \label{eq:sm-record}
\end{eqnarray}
Choose a branch of positive probability with overlap greater than $1/2$ and omit its index $r$. Every operation conditioned on a classical message is now specified. The two contractions $K_A$ and $K_B$ can therefore be used independently as local filters. They succeed jointly with probability $p$ and then give the state $\omega$ with $f=\Tr(\Phi_2\omega)>1/2$.

On $n$ blocks of $k$ copies put $L_A=K_A^{\otimes n}$ and $L_B=K_B^{\otimes n}$. For settings $X$ and $Y$, let $\{P_{a|X}\}$ and $\{P_{b|Y}\}$ be basis measurements in dimension $D=2^n$. The positive operator-valued measurements (POVMs) on the original copies have effects
\begin{eqnarray}
 M_{a|X}=L_A^\dagger P_{a|X}L_A,\qquad M_{\varnothing|X}=\id-L_A^\dagger L_A,\qquad
 N_{b|Y}=L_B^\dagger P_{b|Y}L_B,\qquad N_{\varnothing|Y}=\id-L_B^\dagger L_B .
 \label{eq:sm-effects}
\end{eqnarray}
The basis labels are the valid answers and $\varnothing$ denotes failure. The effects sum to the identity on each side. For two valid answers the probabilities are
\begin{eqnarray}
 P(a,b|X,Y)=\Tr[(M_{a|X}\otimes N_{b|Y})\rho^{\otimes kn}]
 =p^n\Tr[(P_{a|X}\otimes P_{b|Y})\omega^{\otimes n}].
 \label{eq:sm-stat}
\end{eqnarray}
Thus both answers are valid with probability $p^n$ for every pair of settings.

We choose the settings and the winning pairs of answers as in the Khot--Vishnoi game~\cite{Khot,KV}. Index the coordinates of a binary string of length $D$ by $i\in\{0,1\}^n$. The $D$ strings $h_s$ with entries $h_s(i)=s\cdot i$ modulo two form the Hadamard subgroup $H$. A question is a coset $[u]=u+H$ and a valid answer is a member of that coset. All additions of strings are modulo two. The referee draws $u$ uniformly from $\{0,1\}^D$ and independently draws a string $z$ whose bits are independent with $\Pr(z_i=1)=(1-t)/2$, where $0<t\leq1$. Alice receives $[u]$ and Bob receives $[u+z]$. They win when their answers are valid and add up to $z$.

Denote the set of questions by $\mathcal X$, with $|\mathcal X|=2^D/D$. The winning probability $W$ and the probability $Q$ of two valid answers on independent uniform questions are given by
\begin{eqnarray}
 W=\E_{u,z}\sum_{a\in[u]}P(a,a+z|[u],[u+z]),\qquad
 Q=\frac{1}{|\mathcal X|^2}\sum_{X,Y\in\mathcal X}\sum_{a\in X,b\in Y}P(a,b|X,Y).
 \label{eq:sm-wq}
\end{eqnarray}
The two averages use the same conditional probabilities. The first weights the questions according to the noise $z$ and the second gives every pair of questions equal weight.

For a deterministic local strategy let $A(u)$ be one if Alice returns $u$ on input $[u]$ and zero otherwise. Define $B$ similarly. Write $r_A,r_B$ for the fractions of questions on which the respective answers are valid. Each observer selects one representative from each answered coset, so $\E A=r_A/D$ and $\E B=r_B/D$. The indicator of a win for fixed $u,z$ is $\sum_{h\in H} A(u+h)B(u+h+z)$. By translation invariance of the uniform measure,
\begin{eqnarray}
 W=D\,\E_{u,z} A(u)B(u+z)=D\langle A,T_tB\rangle,\qquad Q=r_A r_B ,
 \label{eq:sm-deterministic}
\end{eqnarray}
where $T_tB(u)=\E_z B(u+z)$ and the inner product uses the uniform measure on binary strings.

The characters $\prod_{i\in S}(-1)^{u_i}$ form an orthonormal eigenbasis of $T_t$ with eigenvalues $t^{|S|}$. Thus $T_t$ is self-adjoint and $T_t=T_{\sqrt{x}}T_{\sqrt{y}}$ whenever $xy=t^2$ and $0<x,y\leq1$. The Bonami--Beckner inequality gives $\|T_{\sqrt{x}} A\|_2\leq\|A\|_{1+x}$~\cite{Bonami,Beckner}. Applying Cauchy--Schwarz and using the two indicator functions gives
\begin{eqnarray}
 W&=&D\langle T_{\sqrt{x}}A,T_{\sqrt{y}}B\rangle\leq D\|T_{\sqrt{x}}A\|_2\|T_{\sqrt{y}}B\|_2\nonumber\\
 &\leq&D\|A\|_{1+x}\|B\|_{1+y}
 =D^{1-\alpha-\beta}r_A^\alpha r_B^\beta,\qquad
 \alpha=\frac{1}{1+x},\qquad\beta=\frac{1}{1+y}.
 \label{eq:sm-hyp}
\end{eqnarray}

For $x=y=t=1/n$, both exponents equal $\gamma=n/(n+1)$. For fixed hidden variable $\lambda$ we have $W_\lambda\leq D^{1-2\gamma}Q_\lambda^\gamma$. Every local hidden-variable model is a mixture of deterministic strategies~\cite{Fine}. Averaging and using concavity gives
\begin{eqnarray}
 W\leq D^{1-2\gamma}\E_\lambda Q_\lambda^\gamma
 \leq D^{1-2\gamma}Q^\gamma\leq\frac{4}{D}Q^\gamma ,
 \label{eq:sm-symmetric}
\end{eqnarray}
where $D^{2-2\gamma}=2^{2n/(n+1)}\leq4$. The tangent to the last expression at any fixed $q>0$ gives the Bell inequality
\begin{eqnarray}
 W\leq \frac{4}{D}\left[q^\gamma+\gamma q^{\gamma-1}(Q-q)\right]
 =\frac{4}{Dq^{1/(n+1)}}\frac{q+nQ}{n+1}.
 \label{eq:sm-tangent}
\end{eqnarray}
For fixed $q$ this is linear in the observed probabilities. The two right-hand sides in Eqs.~\eqref{eq:sm-symmetric} and \eqref{eq:sm-tangent} coincide at $Q=q$ when the coefficient $4/D$ is used in both.

For one-sided erasure we shall keep the two exponents in Eq.~\eqref{eq:sm-hyp} distinct. Let $q_B=\E_\lambda r_B$ be Bob's marginal probability of giving a valid answer on a uniform question. Using $r_A\leq1$ and the concavity of the power $\beta$ gives
\begin{eqnarray}
 W\leq D^{1-\alpha-\beta}q_B^\beta
 \leq D^{1-\alpha-\beta}q^\beta(1-\beta+\beta q_B/q).
 \label{eq:sm-one}
\end{eqnarray}
This inequality holds for arbitrary local responses on Alice's side. As in Eq.~\eqref{eq:sm-tangent}, $q$ is fixed before the measurements.

\section{Bell nonlocality of distillable states on finitely many copies}

For each question $X$ we use the basis measurement associated with that coset~\cite{KV}. Its vectors and projectors are
\begin{eqnarray}
 \ket{v_b}=\frac{1}{\sqrt D}\sum_i(-1)^{b_i}\ket i,\qquad
 P_{b|X}=\ket{v_b}\bra{v_b},\qquad b\in X.
 \label{eq:sm-bases}
\end{eqnarray}
Two different strings in $X$ differ by a nonzero $h_s$, which takes each value $D/2$ times. Thus the $D$ vectors in Eq.~\eqref{eq:sm-bases} form an orthonormal basis. Bob's basis is obtained from Alice's by changing the signs in the coordinates with $z_i=1$. The winning pairs of vectors are precisely the pairs related by these sign changes.

Let $w(\xi)$ be the winning probability on a normalized state $\xi$ in local dimension $D$ when both observers use the basis measurements. With $\ket{\chi_{u,z}}=\ket{v_u}\otimes\ket{v_{u+z}}$, the corresponding operator $B_t$ is
\begin{eqnarray}
 w(\xi)=\Tr(B_t\xi),\qquad
 B_t=\E_{u,z}\sum_{h\in H}\ket{\chi_{u+h,z}}\bra{\chi_{u+h,z}}
 =D\,\E_{u,z}\ket{\chi_{u,z}}\bra{\chi_{u,z}} .
 \label{eq:sm-score}
\end{eqnarray}
All $D$ terms have the same average since $u$ is uniform. The random signs on Alice's side give $\E_u(-1)^{u_i+u_j}=\delta_{ij}$, and the sign changes on Bob's side give $\E_z(-1)^{z_j}=t$. Hence
\begin{eqnarray}
 \ket{\overline\chi}=\E_{u,z}\ket{\chi_{u,z}}
 =\frac1D\sum_{i,j}\E_u(-1)^{u_i+u_j}\E_z(-1)^{z_j}\ket{ij}
 =\frac{t}{\sqrt D}\ket{\Phi_D}.
 \label{eq:sm-mean}
\end{eqnarray}
Subtracting the projector contribution of this mean from Eq.~\eqref{eq:sm-score} gives
\begin{eqnarray}
 B_t-t^2\Phi_D=D\,\E_{u,z}\big(\ket{\chi_{u,z}}-\ket{\overline\chi}\big)
 \big(\bra{\chi_{u,z}}-\bra{\overline\chi}\big)\geq0 .
 \label{eq:sm-positive}
\end{eqnarray}
Thus $w(\xi)\geq t^2\Tr(\Phi_D\xi)$ for every $\xi$. Grouping the particles by party gives $\Phi_D=\Phi_2^{\otimes n}$. Using Eqs.~\eqref{eq:sm-stat} and \eqref{eq:sm-wq} on the original copies yields
\begin{eqnarray}
 Q=p^n,\qquad W=p^n w(\omega^{\otimes n})\geq p^n t^2 f^n .
 \label{eq:sm-scores}
\end{eqnarray}
For $t=1/n$ we choose the Bell inequality in Eq.~\eqref{eq:sm-tangent} with $q=p^n$. Dividing the quantum winning probability and the local bound at $Q=q$ by the probability $p^n/D$ for uniformly random answers upon success gives
\begin{eqnarray}
 \frac{W_{\rm qm}}{p^n/D}\geq\frac{(2f)^n}{n^2},\qquad
 \frac{W_{\rm LHV}}{p^n/D}\leq 4p^{-n/(n+1)}\leq\frac4p .
 \label{eq:sm-comparison}
\end{eqnarray}
Since $p>0$ and $2f>1$, Eq.~\eqref{eq:sm-comparison} gives a violation for a finite $n$. This proves the result for general POVMs.

We next construct local projective measurements on the original spaces. Let $P_A,P_B$ be the support projections of $K_A^\dagger K_A,K_B^\dagger K_B$. Both have rank two since a rank-one local filter would yield a separable output with overlap at most $1/2$. Identify the ranges of $P_A,P_B$ with qubit spaces. With $P=P_A\otimes P_B$, define
\begin{eqnarray}
 s=\Tr(P\rho^{\otimes k}),\qquad \sigma=\frac{P\rho^{\otimes k}P}{s}.
 \label{eq:sm-projection}
\end{eqnarray}
The two contractions factor through these projections. Thus $s\geq p>0$ and local filtering on $\sigma$ gives $\omega$, so $\sigma$ is entangled. On each side we can extend any projective measurement on the product of the projected spaces to the full local space by including the orthogonal complement in the failure outcome.

If $\sigma_A=\sigma_B=\id_2/2$, two local rotations diagonalize the real matrix of Pauli correlations, with signed diagonal entries. This gives a Bell diagonal state. For Bell weights $\lambda_i$, the eigenvalues of the partial transpose are $1/2-\lambda_i$ up to a permutation. Since $\sigma$ is entangled, the largest weight exceeds $1/2$~\cite{Peres,HHH}. Local unitaries take the corresponding Bell vector to $\ket{\Phi_2}$. We can now use the game bases on the projected spaces directly. Equation~\eqref{eq:sm-comparison} applies with $p=s$ and $f=\max_i\lambda_i$.

Otherwise, exchange the parties if necessary so that $\sigma_B$ has an eigenvalue $r>1/2$. A single filter on Bob's side suffices to give overlap greater than $1/2$. Indeed, on a qubit the reduction map $X\mapsto\Tr(X)\id-X$ equals $X\mapsto\sigma_y X^{\rm T}\sigma_y^\dagger$, where $\sigma_y$ is the Pauli $Y$ matrix. Applying this map on Alice's side shows that $\id\otimes\sigma_B-\sigma$ is unitarily equivalent to $\sigma^{T_A}$ and has a negative eigenvalue~\cite{Peres,HHH,Reduction}. Write the corresponding eigenvector as $(\id\otimes F^\dagger)\ket{\Phi_2}$ up to a scalar and rescale $F$ so that $F^\dagger F\leq\id$. Taking the expectation of $\id\otimes\sigma_B-\sigma$ gives
\begin{eqnarray}
 \bra{\Phi_2}(\id\otimes F)\sigma(\id\otimes F^\dagger)\ket{\Phi_2}
 >\frac12\Tr(F^\dagger F\sigma_B)=\frac{p_B}{2}.
 \label{eq:sm-filter}
\end{eqnarray}
The filter succeeds with probability $p_B>0$. Its normalized output $\omega_B$ thus has $f_B=\Tr(\Phi_2\omega_B)>1/2$.

To realize the filter on $n$ projected pairs, put $G=F^{\otimes n}$. For an auxiliary qubit initially in $\ket0$, the map
\begin{eqnarray}
 U\ket{\psi}\ket0=G\ket{\psi}\ket0+\sqrt{\id-G^\dagger G}\ket{\psi}\ket1
 \label{eq:sm-dilation}
\end{eqnarray}
preserves inner products and extends to a unitary on $n+1$ qubits. Bob uses the projectors
\begin{eqnarray}
 U^\dagger(P_{b|Y}\otimes\ket0\bra0)U,\qquad U^\dagger(\id\otimes\ket1\bra1)U .
 \label{eq:sm-projectors}
\end{eqnarray}
For input $\ket0$ these give the effects $G^\dagger P_{b|Y}G$ and $\id-G^\dagger G$ on the first $n$ qubits. They are mutually orthogonal projectors summing to the identity on the joint space for any state of the auxiliary qubit.

Bob obtains this qubit from $m$ further projected pairs, with $m$ odd. In the eigenbasis of $\sigma_B$ label the eigenvector of weight $r$ by zero. Exactly half the binary strings of length $m$ have a majority of zeros. A permutation of the product eigenbasis takes these strings to the strings beginning with zero. The reduced state of the first qubit is diagonal, with probability of one bounded by Hoeffding's inequality~\cite{Hoeffding},
\begin{eqnarray}
 \epsilon_m=\Pr\{\mathrm{Bin}(m,r)<m/2\}\leq \exp[-2m(r-1/2)^2].
 \label{eq:sm-tail}
\end{eqnarray}
Bob uses this first qubit in Eq.~\eqref{eq:sm-projectors} and acts as the identity on the other $m-1$. Alice measures in her game basis on the first $n$ pairs and acts as the identity on the extra $m$ pairs. Conjugating Bob's projectors by the permutation and adjoining the two local orthogonal complements gives projective measurements on $k(n+m)$ original copies.

Joint projection succeeds with probability $s^{n+m}$. Conditional on this event the first $n$ pairs are independent of the extra pairs. Put $q=s^{n+m}p_B^n$ and take $m$ proportional to $n$ so that $\epsilon_m\leq p_B^n/2$, which is possible by Eq.~\eqref{eq:sm-tail}. The zero component of the auxiliary qubit alone gives a lower bound on $W$. The other component contributes at most $s^{n+m}\epsilon_m$ to $Q$. For $t=1/n$ we obtain
\begin{eqnarray}
 W\geq(1-\epsilon_m)q f_B^n/n^2\geq q f_B^n/(2n^2),\qquad
 Q\leq(1-\epsilon_m)q+s^{n+m}\epsilon_m\leq 2q .
 \label{eq:sm-errors}
\end{eqnarray}
Using Eq.~\eqref{eq:sm-tangent} at this fixed $q$, the comparison with local models now reads
\begin{eqnarray}
 \frac{W_{\rm qm}}{q/D}\geq\frac{(2f_B)^n}{2n^2},\qquad
 \frac{W_{\rm LHV}}{q/D}\leq\frac{8}{q^{1/(n+1)}}\leq\frac{8}{s^{1+m/n}p_B}\quad (Q\leq 2q).
 \label{eq:sm-final}
\end{eqnarray}
The last bound stays finite as $n$ increases since $m/n$ is bounded. The quantum expression diverges. Thus every two-way distillable state violates a Bell inequality under local projective measurements on finitely many copies.

\section{Number of copies under one-sided erasure}

Let $\ket e$ be orthogonal to Bob's qubit space and let $0<\eta\leq1$. The two-qubit state before transmission and the qubit--qutrit state after erasure are
\begin{eqnarray}
 \tau=\frac{\Phi_2}{2}+\frac{\id_4}{8},\qquad
 \rho_\eta=\eta\tau+(1-\eta)\frac{\id_2}{2}\otimes\ket e\bra e .
 \label{eq:sm-erasure}
\end{eqnarray}
Let $N(\eta)$ denote the least $n$ for which some local POVMs on $\rho_\eta^{\otimes n}$ give a Bell violation. We give an upper bound using projective measurements and a lower bound valid for all POVMs.

On $n$ copies Alice measures in her game basis. Bob uses his game basis on the subspace in which all particles arrive and assigns the orthogonal complement to failure. This gives $q_B=\eta^n$. Since $\Tr(\Phi_2\tau)=5/8$, Eq.~\eqref{eq:sm-positive} gives $W\geq\eta^n t^2(5/8)^n$. Use Eq.~\eqref{eq:sm-one} at $q=\eta^n$ and write $t^2=xy$. The ratio of the observed $W$ to the right-hand side of this Bell inequality at the observed $q_B$ satisfies
\begin{eqnarray}
 R_n=\frac{W}{D^{1-\alpha-\beta}q_B^\beta}
 &\geq& xy\left(\frac54\right)^n 2^{-n(1-\alpha)}(\eta/2)^{n(1-\beta)}\nonumber\\
 &=& xy\left(\frac54\right)^n
 \exp\left[-n\left(\frac{x\log 2}{1+x}+\frac{y\log(2/\eta)}{1+y}\right)\right].
 \label{eq:sm-ratio}
\end{eqnarray}
The two exponents allow the factor involving $\eta$ to be controlled by $y$ alone. With natural logarithms and $n\geq2$, take
\begin{eqnarray}
 x=\frac{1}{n\log 2},\qquad y=\frac{1}{n\log(2/\eta)} .
 \label{eq:sm-parameters}
\end{eqnarray}
Both numbers lie in $(0,1]$. Each term in the exponent of Eq.~\eqref{eq:sm-ratio} has magnitude at most one, so
\begin{eqnarray}
 R_n\geq\frac{(5/4)^n}{\e^2n^2\log 2\log(2/\eta)} .
 \label{eq:sm-upper}
\end{eqnarray}
For $L=\log(2/\eta)$ and $n=\lceil a\log L\rceil$, the logarithm of the last expression is $[a\log(5/4)-1]\log L-2\log\log L+O(1)$. Thus every fixed $a>1/\log(5/4)$ gives a violation at sufficiently small $\eta$.

To bound $N(\eta)$ from below we evaluate the weights in the local model of Proposition~4 of Ref.~\cite{Critical}. For $T\subseteq\{1,\ldots,n\}$ write $\Omega_T$ for the product state with $\tau$ at the positions in $T$ and $\id_2/2\otimes\ket e\bra e$ elsewhere. The completely erased state is $\Omega_\varnothing$. We have
\begin{eqnarray}
 \rho_\eta^{\otimes n}=\sum_T p_T\Omega_T,\qquad p_T=\eta^{|T|}(1-\eta)^{n-|T|}.
 \label{eq:sm-sectors}
\end{eqnarray}
For each nonempty $T$ we shall mix $\Omega_T$ with a portion of $\Omega_\varnothing$ to obtain a state admitting a local model for all POVMs. The total amount of $\Omega_\varnothing$ needed for these mixtures determines the bound.

Let $k=|T|\geq1$, $d=2^k$ and $\delta=2^{-k}$. The term in $\tau^{\otimes k}$ with white noise on all $k$ pairs has weight $\delta$. Removing it and normalizing leaves a state $\widetilde\tau_k$ with both marginals equal to $\id_d/d$. Equivalently, $\tau^{\otimes k}$ is obtained by depolarizing Bob's part of $\widetilde\tau_k$,
\begin{eqnarray}
 \widetilde\tau_k=\frac{\tau^{\otimes k}-\delta\,\id_{d^2}/d^2}{1-\delta},\qquad
 \mathcal D(X)=(1-\delta)X+\delta\Tr(X)\id_d/d,\qquad
 \tau^{\otimes k}=(\mathrm{id}\otimes\mathcal D)(\widetilde\tau_k).
 \label{eq:sm-channel}
\end{eqnarray}
For a $d$-dimensional system, depolarization by $\mathcal D$ followed by erasure of the whole system with survival probability at most $\delta^{d-1}$ makes all the effective POVMs jointly measurable~\cite{Sekatski}. Take the erasure flag on the $k$ positions to be $\ket e^{\otimes k}$. Since erasure leaves Alice's marginal unchanged, this channel on Bob's side gives the mixture
\begin{eqnarray}
 H_T=q_k\Omega_T+(1-q_k)\Omega_\varnothing,\qquad
 q_k=\delta^{d-1}=2^{-k(2^k-1)} .
 \label{eq:sm-mix}
\end{eqnarray}

To see explicitly how joint measurability gives a local model, absorb the particles outside $T$ into the measurement effects by taking the partial expectation in their fixed local states. Let $G(\d\lambda)$ be a parent POVM for Bob's effective measurements. For each setting $Y$ he can reproduce the outcome $b$ by classical processing with probabilities $p(b|Y,\lambda)$. The parent outcome distribution $\mu$ and Alice's normalized conditional states $\sigma_\lambda$ are determined by
\begin{eqnarray}
 \mu(\d\lambda)\sigma_\lambda=\Tr_B[(\id_d\otimes G(\d\lambda))\widetilde\tau_k].
 \label{eq:sm-parent}
\end{eqnarray}
Alice uses the Born probabilities on $\sigma_\lambda$ for her setting, and Bob uses $p(b|Y,\lambda)$. Integrating the two responses against $\mu$ reproduces all the joint probabilities of $H_T$~\cite{Wiseman,UolaJoint}.

The required weight of $H_T$ in Eq.~\eqref{eq:sm-sectors} is $p_T/q_{|T|}$. Writing $S_n$ for the sum of these weights, we obtain
\begin{eqnarray}
 \rho_\eta^{\otimes n}
 &=&\sum_{T\ne\varnothing}\frac{p_T}{q_{|T|}}H_T+(1-S_n)\Omega_\varnothing,\nonumber\\
 S_n&=&\sum_{k=1}^n\binom nk\eta^k(1-\eta)^{n-k}2^{k(2^k-1)}
 \leq\sum_{k=1}^n\binom nk(\eta\,2^{2^n-1})^k
 =(1+\eta\,2^{2^n-1})^n-1 .
 \label{eq:sm-weights}
\end{eqnarray}
The mixture is convex whenever $S_n\leq1$. In particular, a sufficient condition for Bell locality is
\begin{eqnarray}
 \eta\leq (2^{1/n}-1)2^{1-2^n}.
 \label{eq:sm-sufficient}
\end{eqnarray}
Since $2^{1/n}-1\geq(\log2)/n$, the logarithm of the reciprocal of this threshold is at most $(2^n-1)\log2+\log(n/\log2)$. Thus $\log(1/\eta)\geq C2^n$ suffices for a numerical constant $C$. Whenever the $n$-copy state is local, the states on fewer copies are also local, since the unused particles can be ignored.

For $n=\lfloor b\log\log(1/\eta)\rfloor$ and $0<b<1/\log 2$, we have $2^n\leq[\log(1/\eta)]^{b\log 2}=o(\log(1/\eta))$. The locality condition therefore holds for sufficiently small $\eta$. Combining the two estimates yields
\begin{eqnarray}
 \frac{1}{\log 2}\leq\liminf_{\eta\downarrow0}\frac{N(\eta)}{\log\log(1/\eta)}
 \leq\limsup_{\eta\downarrow0}\frac{N(\eta)}{\log\log(1/\eta)}
 \leq\frac{1}{\log(5/4)}.
 \label{eq:sm-order}
\end{eqnarray}
This proves $N(\eta)=\Theta(\log\log(1/\eta))$. The same order holds when both observers are restricted to projective measurements.